\documentclass[a4paper,reqno]{amsart}

\usepackage{tgschola}

\usepackage{latexsym}
\usepackage[english]{babel}
\usepackage{fancyhdr}
\usepackage[mathscr]{eucal}
\usepackage{amsmath}
\usepackage{mathrsfs}
\usepackage{mathtools}
\usepackage{amsthm}
\usepackage{amsfonts}
\usepackage{amssymb}
\usepackage{amscd}
\usepackage{bbm}
\usepackage{graphicx}
\usepackage{graphics}
\usepackage{latexsym}
\usepackage{color}
\usepackage{pifont}
\usepackage{tikz}
\usepackage[normalem]{ulem}
\usepackage{changepage}

\usepackage{geometry}

\usepackage{makecell}

\newcommand{\ud}{\mathrm{d}}

\theoremstyle{plain}

\theoremstyle{definition}

\newtheorem*{remark*}{Remark}

\numberwithin{equation}{section}

\begin{document}

\title[Metronomic pharmacokinetics and PFS times]
{Reshaping the treatment function in metronomic chemotherapy: a dynamical-system study of progression-free survival in metastatic gastrointestinal cancer}

\author[G.~Kostadinovski]{Gjorgi Kostadinovski}
\address[G.~Kostadinovski]{AUBG -- American University in Bulgaria, Blagoevgrad}
\email{gdk240@aubg.edu}

\author[M.~L.~Manca]{Maria Laura Manca}
\address[M.~L.~Manca]{
Department of Clinical and Experimental Medicine, University of Pisa \\ and Hospital-University of Pisa}
\email{laura.manca@unipi.it}

\author[A.~Michelangeli]{Alessandro Michelangeli}
\address[A.~Michelangeli]{Mathematics and Science Department, AUBG Blagoevgrad \\
and Hausdorff Center for Mathematics, HCM Bonn\\ and  Trieste Institute for Theoretical Quantum Technologies, TQT Trieste}
\email{amichelangeli@aubg.edu}

\author[S.~Srebreva]{Silvia Srebreva}
\address[S.~Srebreva]{AUBG -- American University in Bulgaria, Blagoevgrad}
\email{sgs230@aubg.edu}

\author[K.~Stoychev]{Kaloyan Stoychev}
\address[K.~Stoychev]{AUBG -- American University in Bulgaria, Blagoevgrad}
\email{kps240@aubg.edu}

\date{\today}

\subjclass[2020]{92-10, 92C45, 92C50}

\keywords{Mathematical modelling in oncology. Metronomic chemotherapy. Cancer therapy optimisation. State-dependent feedback. Progression-free survival. Treatment function.}

\thanks{\emph{Acknowledgements.} For this work, A.M.~gratefully acknowledges support from the David Flanagan funds at the AUBG, American University Bulgaria, the Alexander von Humboldt Foundation, Germany, and the Italian National Institute for Advanced Mathematics, INdAM. L.M., A.M., and S.S.~are indebted to Prof.~V.~Georgiev for several insightful discussions on the subject of this investigation. Preliminary results of this project were presented by G.K.~and K.S.~at the AUBG 2025 Fellowship of Mind conference in Blagoevgrad, Bulgaria; the authors gratefully acknowledge the organisers for the invitation.}

  \begin{abstract}
  We consider metronomic chemotherapy in metastatic gastrointestinal cancer through a recently calibrated dynamical-system model accounting for tumour growth, angiogenesis, and immune interactions, with parameters optimised from clinical data of progressive-disease patients. We explore four strategies of reshaping the treatment function while preserving the dose exposure integrated over the whole treatment horizon, up to a tiny perturbation: (1) a re-parametrisation of the baseline metronomic profile, (2) a bounded state-dependent feedback in which the dosing responds in real time to the tumour burden, (3) a small-amplitude periodic temporal modulation, and (4) a two-day splitting of the initial bolus. Re-parametrisation and closed-loop feedback (amplitude up to 30\%) predict PFS extension within the model, whereas the periodic modulation leaves the mean PFS essentially unchanged and the bolus splitting leaves it unchanged to within one day, so that neither is a useful optimisation lever. A consistency check on the stable-disease subgroup, for which PFS is undefined, confirms that the two exposure-redirecting strategies do not drive stable patients into progression. These findings suggest that optimising pharmacokinetic parameters within toxicity constraints, and in particular letting the treatment function respond to the patient-specific tumour dynamics, could improve clinical outcomes within the model. This preliminary framework is intended as a basis for a more systematic analysis, with the aim of providing qualitative hypotheses to be tested by clinical oncologists in refining metronomic chemotherapy protocols.
\end{abstract}

\maketitle

% \tableofcontents

\section{Introduction: background and goals}\label{sec:intro}

Optimising cancer treatment is a persistent challenge in the clinic. In conventional chemo\-therapy, dosing is typically delivered at or near the maximum tolerated dose in intermittent cycles, so as to maximise the cytotoxic effect per administration. However, evidence suggests \cite{bocci2002, andre2014} that lower doses can be effective, exhibiting cytotoxic, anti-angiogenic, and immune-stimulating properties. This has spurred the development of \emph{metronomic chemotherapy}: frequent, low-dose administration, well below the maximum tolerated dose.

Metronomic therapy is gaining traction for palliative care due to its efficacy and low toxicity, especially in paediatric and elderly patients \cite{Bocci2016,Banchi2022,Bandini2024}. Its anticancer mechanisms include direct cytotoxicity, angiogenesis inhibition, and immune modulation, the latter two potentially being central to its action.

Despite progress in treatment options, deciding on the ideal dosage and schedule that balances effectiveness and side effects is still largely based on observation. This complexity is due to the intricate relationship between tumour growth and its surroundings, where angiogenesis and immune responses influence treatment success. Patient-specific differences in these factors add another layer of difficulty to therapeutic optimisation.

The goal of this work was to simulate the effect of the dosing, particularly the treatment function, within a realistic mathematical model for tumour burden evolution, developed by Sch\"{a}ttler et al.~\cite{schattler2016} and recently adapted and thoroughly analysed on patient data by Manca, Michelangeli, et al.~\cite{MancaEtAl2026}. The present project can indeed be regarded as a direct spin-off of \cite{MancaEtAl2026}.

Using the optimised (best-fitting) parameters of the mathematical model, we examined how suitable modifications of the treatment function impact the predicted progression-free survival (PFS) of each patient.

 Four distinct reshaping strategies are considered, at approximately preserved total dose exposure and within a perturbative envelope from the baseline clinical dosing:
 \begin{enumerate}
  \item a re-parametrisation of the metronomic profile -- modified bolus, amplitude, and decay rate;
  \item a bounded state-dependent feedback in which the dosing responds in real time to the current tumour burden;
  \item a small-amplitude sinusoidal modulation of the baseline in a range of modulation periods;
  \item and a two-day splitting of the initial bolus, a fraction of which is deferred from day 1 to day 2.
 \end{enumerate}
 The first strategy predicted PFS extensions of approximately $12\%$ of the clinical PFS on average across the cohort; the second strategy predicted the largest PFS extensions, ranging from $2\%$ to $40\%$ of the clinical PFS for the vast majority of the PD patients; the third strategy left the mean PFS essentially unchanged, and the fourth left it unchanged to within one day, so that neither proved to be a useful optimisation lever.

 As an internal consistency control, the two exposure-redirecting strategies were re-applied to the stable-disease patients, confirming that neither drives a stable patient into progression.

  The underlying long-term goal is to provide mathematical evidence, within the scope of the considered evolutionary model, for the development of a metronomic chemotherapy protocol that prolongs the PFS of progressive-disease patients.

    The strength of the present results is essentially qualitative: the absolute figures of the predicted PFS gains rely on operational assumptions adopted for concreteness (a proxy for toxicity based on an operational notion of total dose exposure, the re-use of the model's parameters fitted under the original pharmacokinetics, the specific functional forms of the reshaped treatment functions, and the finite sampling resolution of the Monte Carlo searches) whose specific values are not the point, whereas the direction, ordering, and order of magnitude of the effects are consistent in the case tested within the modelling framework adopted.

%   This is information that can assist clinical oncologists in evaluating how the simulated biological mechanisms respond to variations in the treatment protocol.

\section{Reference trial design and patient population}

 For the present analysis we refer to the phase-II clinical trial (European Clinical Trial Database EudraCT 2007-000065-38) analysed in \cite{MancaEtAl2026}, which enrolled and assessed patients with confirmed metastatic gastrointestinal cancer, specifically, 17 PD (one outlier left out), and 13 SD.

Patients had undergone primary tumour resection and received at least two prior treatment lines with chemotherapeutic approach. The administered therapy was a combination of Cyclophosphamide (Day 1: 500 mg/m$^2$ IV, followed by 50 mg/day oral), UFT Tegafur/Uracil (from Day 2: 100 mg twice daily oral), and Celecoxib (from Day 2: 200 mg twice daily oral). Tumour burden was measured at baseline and at about 4 and 8 weeks, and the PFS was then subsequently assessed.

The study observed no partial (PR) or complete (CR) responses. Instead, patients were classified as having \emph{progressive disease} (PD), defined by a $\geqslant 20\%$ increase in target lesion size, or \emph{stable disease} (SD), indicating neither PR nor PD criteria were met.

\section{Mathematical model}

In the study \cite{MancaEtAl2026}, a mathematical model of metastatic response to metronomic chemotherapy was suitably adapted and thoroughly tested using the aforementioned experimental database EudraCT 2007-000065-38.

Originally developed by Sch\"{a}ttler et al.~\cite{schattler2016}, it integrates earlier modelling work from Hahnfeldt et al.~\cite{hahnfeldt1999} and Stepanova \cite{stepanova1980}, and is designed to account for angiogenic signalling between the tumour and its vasculature, as well as tumour-inhibiting effects from tumour-immune system interactions.

The model consists of the following minimally parametrised system of three coupled ordinary differential equations
\begin{eqnarray}\label{eq:ODEs}
 \frac{\ud p}{\ud t} &=& -\xi p\log\left(\frac{p}{q}\right) - \theta pr - \varphi_1 pu \,, \label{model1}\\
 \frac{\ud q}{\ud t} &=& bp - (\mu + dp^{2/3})q - \varphi_2 qu\,, \label{model2}\\
 \frac{\ud r}{\ud t} &=& \alpha(p - \beta p^2)r + \gamma - \delta r + \varphi_3 ru\,, \label{model3}
\end{eqnarray}
in the unknowns $p\equiv p(t)$, $q\equiv q(t)$, $r\equiv r(t)$.

 Here the tumour burden $p(t)$ expresses the sum, at time $t$ measured in days, of the longest diameters in millimetres of the patient's metastatic lesions. It measures the tumour's growth and is the central quantity of interest. The functions $q(t)$ and $r(t)$ provide a quantitative expression, respectively, of the carrying capacity of the tumour's vasculature, and of the immune reaction activity (see \cite[Section ``Mathematical model description'']{MancaEtAl2026}, \cite[Section 2]{schattler2016}, and references therein for details).

Moreover, $u\equiv u(t)$ denotes the treatment function, which in view of the adopted clinical treatment was expressed by
\begin{equation}\label{eq:orig}
 u(t)\,=\,
 \begin{cases}
  \, 2.0 & \quad\textrm{for $t\leqslant$ 1 day (initial bolus)}\,, \\
  \, 0.65\cdot \exp(-t/100) & \quad\textrm{for $t>1$ day (metronomic phase)}\,.
 \end{cases}
\end{equation}

 The model is equipped with 12 positive parameters of biological relevance, expressing specific processes:
 \begin{itemize}
\item $\xi$: tumour growth rate;
\item $\theta$: rate of tumour-cell elimination by the immune system;
\item $\varphi_1$: direct anti-tumour effect of chemotherapy;
\item $b$: rate of tumour-induced vascularisation;
\item $\mu$: natural death rate of endothelial cells;
\item $d$: additional inhibition of vascular decay;
\item $\varphi_2$: chemotherapy's anti-angiogenic effect;
\item $\alpha$: rate of immune system stimulation by tumour presence;
\item $\beta$: immunosuppression coefficient for large tumour burden;
\item $\gamma$: baseline immune system activity;
\item $\delta$: natural death rate of immune cells;
\item $\varphi_3$: chemotherapy's immune-stimulatory effect.
\end{itemize}

The differential equations \eqref{model1}-\eqref{model3} account for the mutual influence of three key biological processes: respectively, tumour growth and response, angiogenesis dynamics, and immune system response.

Mathematically, \eqref{model1}-\eqref{model3} is a non-linear dynamical system with positive initial conditions $p(0)>0$, $q(0)>0$, $r(0)>0$. As argued in \cite[Section ``Mathematical model description'']{MancaEtAl2026}, the right-hand side of \eqref{model1}-\eqref{model3} is locally Lipschitz continuous in $(p,q,r)$, which guarantees local existence and uniqueness of the solution.

\begin{table}[!h]
\centering
\begin{tabular}{|c|c|c|}
\hline
\textbf{Parameter} & \textbf{PD range} & \textbf{SD range} \\
\hline
$\xi$ & 0.093--0.177 & 0.066--0.153 \\
\hline
$\theta$ & 0.389--1.660 & 0.406--1.435 \\
\hline
$\varphi_1$ & 0.0027--0.0086 & 0.0027--0.0084 \\
\hline
$b$ & 1.065--1.919 & 0.927--1.753 \\
\hline
$\mu$ & 0.0018--0.0072 & 0.0026--0.0056 \\
\hline
$d$ & 0.019--0.049 & 0.033--0.079 \\
\hline
$\varphi_2$ & 0.032--0.079 & 0.030--0.080 \\
\hline
$\alpha$ & 0.0027--0.0081 & 0.0014--0.0074 \\
\hline
$\beta$ & 0.0023--0.0071 & 0.0012--0.0070 \\
\hline
$\gamma$ & 0.027--0.064 & 0.021--0.079 \\
\hline
$\delta$ & 0.966--1.817 & 0.899--1.648 \\
\hline
$\varphi_3$ & 0.040--0.091 & 0.021--0.066 \\
\hline
\end{tabular}
\caption{\small Optimal parameter ranges calculated in \cite{MancaEtAl2026}, separated for progressive disease (PD) and stable disease (SD) patients. \normalsize}
\label{tab:parameter_ranges}
\end{table}

\section{Optimisation of the model's parameters}

In the work \cite{MancaEtAl2026}, the above 12 parameters were optimised with respect to the reference database, separately analysing stable disease (SD) and progressive disease (PD) patients.

More precisely, patient by patient across both categories, ranges of biologically acceptable values for each parameter were randomly sampled, and for each 12-tuple
\[
 (\xi, \theta, \varphi_1, b, \mu, d, \varphi_2, \alpha, \beta, \gamma, \delta, \varphi_3)
\]
 the corresponding evolution $p(t)$ was \emph{numerically} calculated from \eqref{model1}-\eqref{model3} using the initial values $p(0)$, $q(0)$, $r(0)$, where $p(0)$ is measured, whereas $q(0)$ and $r(0)$ are determined from baseline VEGF and IL-2 levels (markers of angiogenesis and of the immune system, see \cite{MancaEtAl2026}).  This allows one to compute $p(56)$, the sum of the diameters at 8 weeks, as well as, specifically for PD patients, the predicted progression-free survival (PFS) time. This is detected, following the RECIST 1.1 threshold, as the day, counted from the beginning of the therapy, when $p(t)$ surpasses the initial size $p(0)$ by $20\%$. In the simulations the reference stays $p(0)$ even if the tumour first shrinks.

The optimal parameter tuple for each patient was then selected as the one that minimises the discrepancy
\begin{equation}
 \Big(p_{\textrm{measured}}(56)-p_{\textrm{calculated}}(56)\Big)^2  +  \Big(\textrm{PFS}_{\textrm{measured}}-\textrm{PFS}_{\textrm{calculated}}\Big)^2
\end{equation}
for PD patients, or just the discrepancy
\begin{equation}
 \Big(p_{\textrm{measured}}(56)-p_{\textrm{calculated}}(56)\Big)^2
\end{equation}
for SD patients.
% Table \ref{tab:patient_parameters} collects the result exported from \cite{MancaEtAl2026}.

The resulting patient-to-patient variability in the optimised parameter tuples proves biologically plausible; the corresponding ranges are reported in Table~\ref{tab:parameter_ranges}.

% 1: re-parametrisation of the treatment function

\section{Dosing reshaping: strategies and constraints}\label{sec:reparam}

Within the model \eqref{eq:ODEs} we explored how changes to pharmacokinetics, and consequently to the treatment function $u(t)$ from \eqref{eq:orig}, influence the predicted progression-free survival of PD patients.

We restrict attention to the PD cohort. The reshaping strategies are assessed by their effect on the PFS, which by the RECIST 1.1 progression criterion is defined only for patients whose tumour burden crosses the $20\%$ threshold within the trial window -- that is, the PD patients. The SD patients, who by definition do not reach this threshold during the observation period, admit no measurable PFS endpoint and are therefore excluded from the optimisation.

 Modifications of the original treatment function must preserve biological plausibility in a general sense.
 \begin{enumerate}
  \item[1.] The modified treatment function should remain front-loaded in time. Standard chemotherapy practice, and metronomic practice in particular, concentrates dosing in the early phase of treatment for several reasons: the clonal burden of drug-sensitive cells is maximal at baseline; resistance mechanisms tend to develop with time, making early exposure more effective per unit dose; the patient's performance status is typically best at treatment initiation; and, specifically relevant to the present model, the $\varphi_1 p u$ and $\varphi_2 q u$ terms in \eqref{model1}-\eqref{model2} scale with $p$ and $q$, which are larger in the early phase, so that a front-loaded $u(t)$ exploits this non-linearity most efficiently.
  \item[2.] The modifications must be `small' in a perturbative sense with respect to the baseline $u(t)$ in \eqref{eq:orig}, so as to ensure that the resulting dynamics of \eqref{model1}-\eqref{model3} do not move outside the regime in which the fitted parameters were validated.
  \item[3.] Dose levels cannot exceed dangerous toxicity limits. This restricts how much the dose can be increased, even if mathematically further increases would result in longer PFS.
    \item[4.] The temporal extent of the initial bolus is held fixed at one day in Strategies 1--3 below: only the amplitudes $u_1$, $U$ and the decay constant $\tau$ in \eqref{eq:updated} are varied, while the bolus window $[0,1]$ is not treated as a free parameter. This is a deliberate model-consistency constraint -- the 12 parameters of \eqref{model1}-\eqref{model3} were fitted in \cite{MancaEtAl2026} under a one-day bolus, and altering the bolus duration would reshape the initial loading in a qualitatively different way from rescaling $u_1$, potentially moving the dynamics outside the regime in which those parameters were validated. Strategy 4 relaxes this constraint in the mildest way, redistributing the unchanged bolus amount over the first two days; treating the bolus duration more generally as a free parameter is left to future work.
 \end{enumerate}

%  The results of this procedure are reported in Sections \ref{sec:incresdostest} and \ref{sec:constraineddose} below.

The four strategies analysed are the following, listed with the two that proved effective first and the two that did not afterwards.

 \medskip

 \textbf{Strategy 1. Re-parametrisation of the original metronomic treatment.} This is the scenario of alternative treatment functions with the same shape \eqref{eq:orig}, but with modified bolus and exponential taper values. It probes the question of which combination of initial amplitude and decay rate of the exponential taper, within the same functional family and at fixed cumulative exposure, maximises the predicted PFS.

 \medskip

 \textbf{Strategy 2. Bounded state-dependent feedback.} This is the scenario of a closed-loop treatment function in which the dosing is modulated in real time by the current tumour burden $p(t)$, within a perturbative deviation from the baseline \eqref{eq:orig}. It explores whether letting the treatment function respond to the patient-specific tumour dynamics improves the predicted PFS, as compared to the open-loop protocols of Strategies 1, 3, and 4.

 \medskip

 \textbf{Strategy 3. Small-amplitude temporal modulation.} This is the scenario of a small periodic perturbation superimposed on the baseline treatment function \eqref{eq:orig}, at essentially unchanged cumulative exposure. It probes the sensitivity of the predicted PFS to the temporal rhythm of the dosing and, in particular, aims at identifying any characteristic timescale of the $(p,q,r)$ dynamics susceptible to resonant enhancement of the immune-stimulatory term $\varphi_3 r u$.

 \medskip

 \textbf{Strategy 4. Two-day bolus splitting.} This is the scenario in which the one-day initial bolus of \eqref{eq:orig} is spread over the first two days of treatment, a fraction $s\in[0,1]$ of it being deferred from day 1 to day 2 while the metronomic taper is left unchanged, at exactly preserved cumulative exposure. It probes whether the timing of the initial loading, as distinct from its amount, has a measurable effect on the predicted PFS.

 \section{Test on increasing dosing}\label{sec:incresdostest}

 \begin{figure}[t!]
    \centering
    \includegraphics[width=9cm]{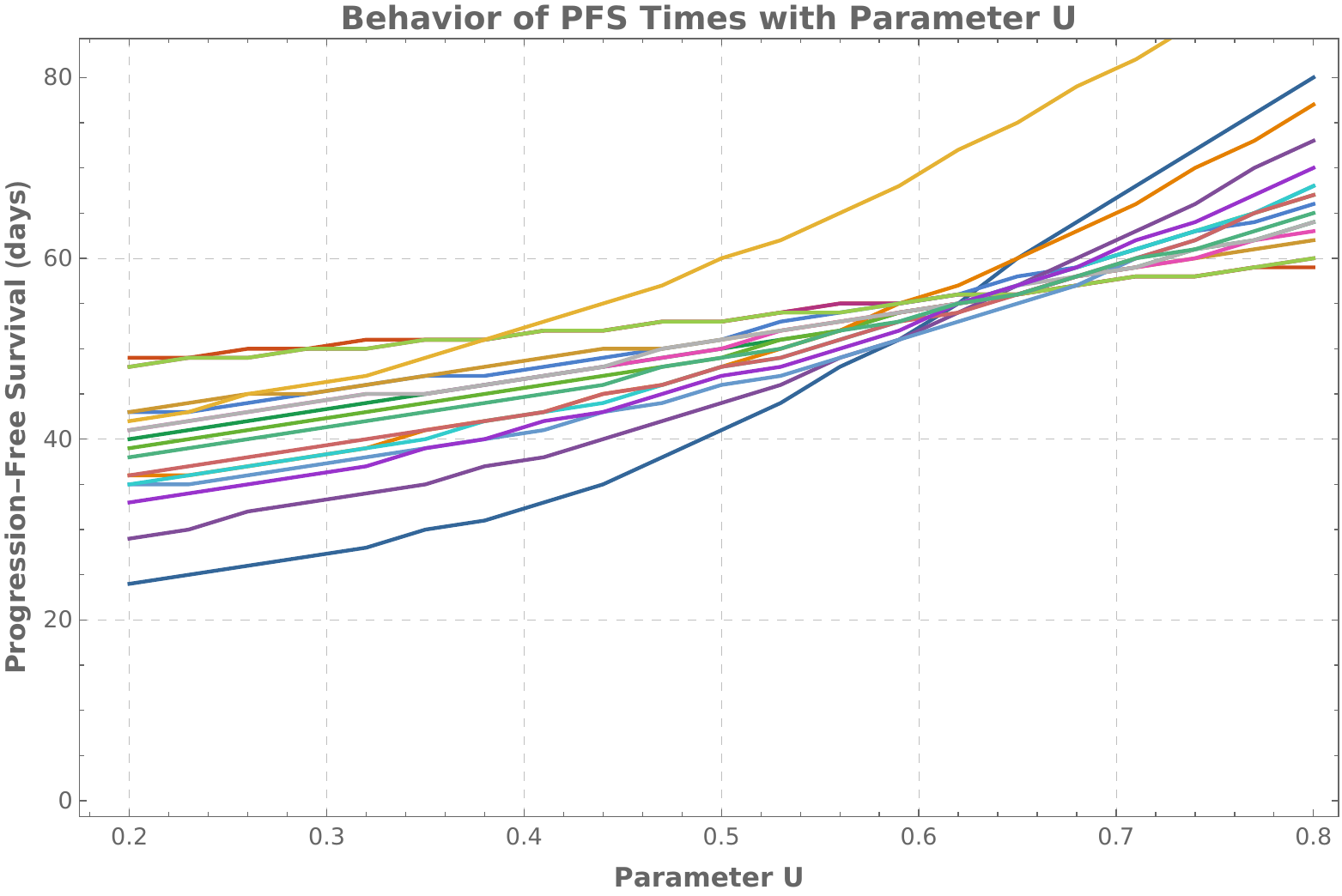}
    \caption{\small
    Progression-free survival (PFS) times calculated for 18 PD patients of the dataset from \cite{MancaEtAl2026}, as the $U$ parameter in \eqref{eq:updated} is varied across the range indicated on the horizontal axis. \normalsize}
    \label{fig:Uevol_PFStimes}
\end{figure}

  As a preliminary check of the model's response, we re-calculated the patient-specific tumour burden evolutions $p(t)$ under global increases or decreases in dosing. In practice, suitably tuning one of the parameters $u_1,U,\tau$ in
\begin{equation}\label{eq:updated}
 u(t)\,=\,
 \begin{cases}
  \, u_1 & \quad\textrm{for $0\leqslant t\leqslant 1$}\,, \\
  \, U\cdot \exp(-t/\tau) & \quad\textrm{for $t>1$}\,,
 \end{cases}
\end{equation}
% tuning $u_1,U,\tau$ around their original values $u_1=2.0$, $U=0.65$, $\tau=100$.
%   \eqref{eq:updated}
 leads to a treatment function $u(t)$ larger or smaller than \eqref{eq:orig}. From the resulting modified evolution $p(t)$ for each patient, we recomputed the PFS.

 The model confirms, as intuitively expected, that a smaller dose results in faster tumour progression and hence shorter PFS times, while a larger dose leads to slower progression and longer PFS times.

 In particular, Figure \ref{fig:Uevol_PFStimes} shows that increasing $U$ (at fixed $u_1$ and $\tau$) results in longer predicted PFS times. Analogous results are observed numerically when adjusting $u_1$ or $\tau$.

 This is merely a test of the model's response: it does not implement any biological cap in the toxicity (Section \ref{sec:reparam}).

 \section{Treatment optimisation at fixed total dose exposure}\label{sec:constraineddose}

 We implemented the re-parametrisation \eqref{eq:updated} for the treatment function $u(t)$ (Strategy 1 of Section \ref{sec:reparam}), superimposing a rudimentary but meaningful constraint to cap the overall toxicity.

 For each elementary span of time $\ud t$ we considered the quantity $u(t)\ud t$, intuitively representing the organism's exposure to the concentration of chemotherapy agents during that interval. Integrating $u(t)\ud t$ over the entire clinical horizon yields a natural notion of total dose exposure (TDE), which, for the treatment function \eqref{eq:updated}, is
  \begin{equation}\label{eq:TDE56}
  \int_0^{T_{\textrm{tr}}}u(t)\,\ud t\,=\,u_1+\tau\,Ue^{-1/\tau}-\tau\,Ue^{-T_{\textrm{tr}}/\tau}\,,
 \end{equation}
 where $T_{\textrm{tr}}$ indicates the actual duration of the treatment.
 For the present purposes, a quantity of the type \eqref{eq:TDE56} was only meant to provide a reference with respect to which to express the perturbative degree of the considered reshaping strategies -- a rough but still meaningful quantification of the global dose, with the obvious limitations indicated below. For this reason, there was no conceptual loss in replacing in practice \eqref{eq:TDE56} with the further simplified expression
 \begin{equation}\label{eq:TDE}
  \mathrm{TDE}\,=\,\int_0^{+\infty}u(t)\,\ud t\,=\,u_1+\tau\,Ue^{-1/\tau}\,,
 \end{equation}
  adopted henceforth. The integral in \eqref{eq:TDE} (as well as in \eqref{eq:TDE56}) aggregates both phases of \eqref{eq:updated}: the term $u_1$ is the contribution of the initial bolus on $[0,1]$, while $\tau Ue^{-1/\tau}$ collects the full metronomic decay on $(1,+\infty)$.

  The toxicity cap imposed in \eqref{eq:doseconstraint} below thus constrains the cumulative exposure of the whole protocol, not of the metronomic phase alone.

 \eqref{eq:TDE56}-\eqref{eq:TDE} only provide a crude estimate for the toxicity level in the organism: they do not account, for one, for the rate of natural clearance of the drugs. A full pharmacological treatment of this constraint would require modelling drug clearance, peak-concentration effects, and organ-specific toxicity thresholds, all of which lie beyond the scope of the present qualitative analysis. Yet this simplified cumulative-exposure proxy, in place of a genuine toxicity bound, remains meaningful for testing the \emph{qualitative} response of the model, and \eqref{eq:TDE} is adopted throughout.

 \begin{table}[t!]
\centering
\begin{tabular}{c|cc|ccc}
\hline
\textbf{Patient no.} & \makecell{\textbf{PFS at assessment}\\\textbf{(days)}} & \makecell{\textbf{Updated PFS}\\\textbf{(days)}} & \textbf{Updated $u_1$} & \textbf{Updated $U$} & \textbf{Updated $\tau$} \\
\hline
1 & 60 & 70 & 1.2 & 0.87 & 76 \\
2 & 56 & 59 & 3.0 & 0.84 & 76 \\
3 & 56 & 67 & 3.0 & 0.89 & 72 \\
4 & 56 & 59 & 3.0 & 0.82 & 78 \\
5 & 57 & 64 & 1.2 & 0.89 & 74 \\
6 & 60 & 69 & 1.0 & 0.87 & 76 \\
7 & 58 & 63 & 1.5 & 0.85 & 77 \\
8 & 56 & 61 & 3.0 & 0.84 & 76 \\
9 & 57 & 67 & 1.2 & 0.87 & 76 \\
10 & 56 & 59 & 3.0 & 0.80 & 80 \\
11 & 56 & 62 & 3.0 & 0.86 & 75 \\
12 & 55 & 63 & 1.4 & 0.88 & 75 \\
13 & 57 & 66 & 3.0 & 0.88 & 73 \\
14 & 57 & 66 & 3.0 & 0.88 & 73 \\
15 & 56 & 64 & 1.5 & 0.88 & 75 \\
16 & 57 & 66 & 1.3 & 0.88 & 75 \\
17 & 56 & 63 & 1.1 & 0.86 & 77 \\
18 & 75 & 82 & 1.1 & 0.86 & 77 \\
\hline
\end{tabular}
\medskip
\caption{\small Patient-by-patient PFS optimisation results under the re-parametrisation \eqref{eq:updated} and \eqref{eq:doseconstraint} of the baseline treatment function. \normalsize}
\label{tab:pfs_optimisation}
\end{table}

\begin{table}[t!]
\centering
\begin{tabular}{lcc}
\hline
\textbf{Parameter} & \textbf{Clinical value} & \textbf{Optimised values} \\
\hline
$u_1$ & 2 & 1.0--3.0 \\
$U$ & 0.65 & 0.80--0.89 \\
$\tau$ & 100 & 72--80 \\
\hline
\end{tabular}
\medskip
\caption{\small Parameter ranges from the PFS optimisation of Table \ref{tab:pfs_optimisation} \normalsize}
\label{tab:parameter_ranges2}
\end{table}

\begin{figure}[h!] % Or other placement options like [tbp]
 \begin{adjustwidth}{-1.8cm}{0cm}
    \centering
    \includegraphics[width=14.5cm]{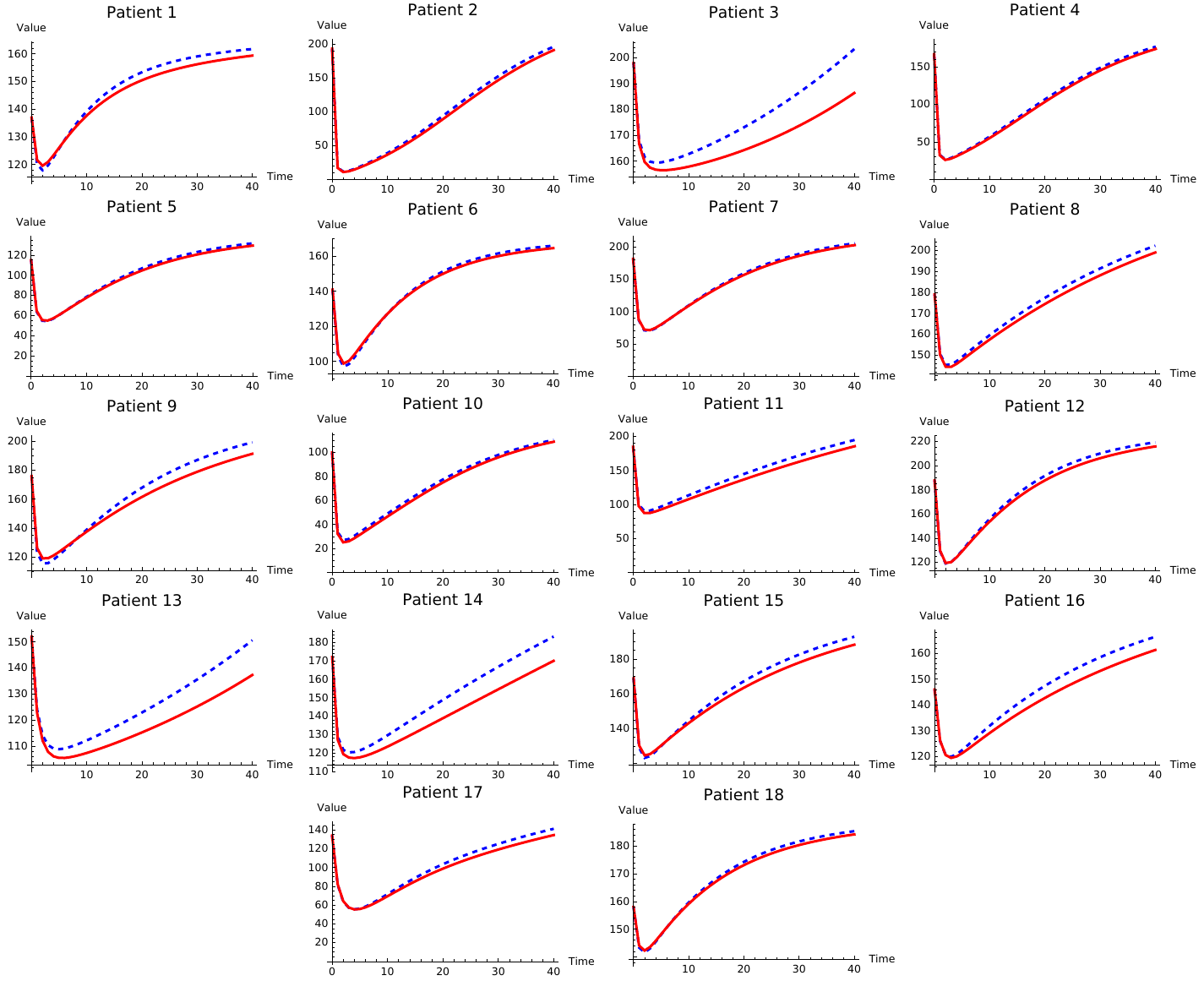}
    \caption{\small Sum $p(t)$ of the diameters calculated for the 18 PD patients of the dataset, under the original dosing protocol \eqref{eq:orig} (dashed blue lines, clinical parameters $u_1=2.0$, $U=0.65$, $\tau=100$) and the optimised protocol \eqref{eq:updated} at fixed total dose exposure \eqref{eq:doseconstraint} (solid red lines, optimised parameters reported in Table \ref{tab:pfs_optimisation}). The horizontal axis represents time in days. In each panel, the optimised protocol initially produces a tumour burden comparable to that of the original dosing, but subsequently exhibits slower growth during the metronomic phase, resulting in longer PFS times. \normalsize}
    \label{fig:optimised_evolutions}
\end{adjustwidth}
\end{figure}

 The constraint was then to consider only minor adjustments to the treatment function that maintain the TDE calculated with the clinical values \eqref{eq:orig}, specifically,
 \begin{equation}
  \mathrm{TDE}\,=\,2 + 100\cdot 0.65\cdot e^{-1/100}\,=\, 66.3532\,.
 \end{equation}
 We then established biologically acceptable ranges for $u_1$, $U$, and $\tau$  from which to extract random values for these parameters subject to the constraint
  \begin{equation}\label{eq:doseconstraint}
  u_1+\tau\,Ue^{-1/\tau}\,=\,\mathrm{TDE}\,=\,66.3532\,.
 \end{equation}
 For each set of choices, we calculated the tumour progression $p(t)$ and, consequently, the PFS times for each PD patient.  Finally, we optimised the choices to achieve the longest progression-free survival, consistent with the prescribed total dose exposure.

 Observe from \eqref{eq:doseconstraint} that imposing
 \begin{equation}\label{eq:u1constr}
  u_1^{\textrm{min}}\,\leqslant\,u_1\,\leqslant\,u_1^{\textrm{max}}
 \end{equation}
 for certain (positive) values $u_1^{\textrm{min}}$ and $u_1^{\textrm{max}}$, forces $U$ to satisfy
 \begin{equation}\label{eq:Uconstr1}
  U^{\textrm{min}}\,\leqslant\,U\,\leqslant\,U^{\textrm{max}}
 \end{equation}
 with
 \begin{equation}\label{eq:Uconstr2}
  \begin{split}
   U^{\textrm{min}}\,&=\,\tau^{-1}e^{1/\tau}(\mathrm{TDE}-u_1^{\textrm{max}})\,, \\
   U^{\textrm{max}}\,&=\,\tau^{-1}e^{1/\tau}(\mathrm{TDE}-u_1^{\textrm{min}})\,.
  \end{split}
 \end{equation}
 We chose fixed bounds on the intervals $[u_1^{\textrm{min}},u_1^{\textrm{max}}]$ and $[U^{\textrm{min}},U^{\textrm{max}}]$: these two constraints together determine numerically the set of admissible values of $\tau$. Explicitly, with respect to the reference values $u_1=2$ and $U=0.65$ (see \eqref{eq:orig} above), we made the operational choice
\begin{equation}\label{eq:optimisu1U}
\begin{aligned}[t]
u_1^{\textrm{min}} \,&=\, 1, & u_1^{\textrm{max}} \,&=\, 3\,, \\
U^{\textrm{min}} \,&=\, 0.30, & U^{\textrm{max}} \,&=\, 0.90\,,
\end{aligned}
\end{equation}
 yielding
 \begin{equation}\label{eq:optimistau}
  71 \,\leqslant\, \tau \,\leqslant\, 218
 \end{equation}
 (the reference value in \eqref{eq:orig} was $\tau=100$). The optimisation windows \eqref{eq:optimisu1U}-\eqref{eq:optimistau} ($\pm50\%$ from baseline) are in line with analogous choices made in \cite{MancaEtAl2026} ($\pm100\%$ or more from baseline therein) and via the constraint \eqref{eq:doseconstraint} any sampling in such optimisation windows meets the assumption of TDE preservation.

The result of this procedure for $N=10^6$ admissible random triplets $(u_1,U,\tau)$ is summarised in Tables \ref{tab:pfs_optimisation} and \ref{tab:parameter_ranges2}, and Figure \ref{fig:optimised_evolutions}.

 Table \ref{tab:pfs_optimisation} compares, patient by patient, the clinical PFS with the PFS predicted under the optimal triplet $(u_1, U, \tau)$.

 Averaged across the PD patients, the predicted PFS extension amounts to approximately $12\%$ of the observed clinical PFS; notably, the optimisation consistently selects $\tau$ near the lower end of its admissible window, $U$ near the upper end, while $u_1$ splits into two patient-specific regimes clustered near $u_1=1$ and $u_1=3$. In particular, the model predicts that a more front-loaded taper (lower $\tau$) yields longer PFS at fixed TDE.

 Two remarks on the treatment horizon are in order. First, in clinical practice metronomic chemotherapy is discontinued upon documented disease progression; the present analysis is implicitly consistent with this rule, since the PFS first-passage time -- the day on which $p(t)$ first exceeds $1.2\,p(0)$ -- terminates the relevant time window, and the dosing beyond that point does not affect the predicted PFS: it enters the analysis only through the constraint \eqref{eq:doseconstraint}. Second, the optimised profiles select $\tau$ in the range $72$--$80$ days, shorter than the clinical value $\tau=100$, so that the metronomic contribution becomes negligible by $t\simeq 3\tau\simeq 216$--$240$ days. Since the PFS of all PD patients in the dataset is reached
well before that horizon, this extinction of the dosing is inconsequential here; were the model applied to patients with substantially longer PFS, however, the effective end of treatment would occur earlier under the optimised profile than under the clinical one, a boundary condition to be kept in mind in any such extension.

  Figure \ref{fig:optimised_evolutions} illustrates the individual tumour burden evolutions $p(t)$ calculated with the optimised treatment function, and compares them to the evolutions under the clinical dosing \eqref{eq:orig}.

   We stress that such outcomes are to be read as \emph{qualitative} indications, in the sense stated in Section \ref{sec:intro}: the absolute values of the optimised parameters and of the associated PFS gains reflect the TDE proxy for toxicity, the re-use of the 12-parameter tuples fitted under the original pharmacokinetics, and the finite sampling resolution, whereas the direction, ordering, and order of magnitude of the effects are consistent within the modelling framework adopted.

\section{Bounded state-dependent treatment feedback}\label{sec:feedback}

The protocols of Sections \ref{sec:incresdostest} and \ref{sec:constraineddose} are \emph{open-loop}: $u(t)$ is prescribed as a function of $t$ alone. A \emph{closed-loop} refinement makes the dosing at time $t$ depend on the current state of the system, thereby adapting to the patient-specific dynamics. Of the three state variables, $p(t)$ is the one monitored in clinical practice and the one entering the definition of PFS; it is therefore the feedback variable adopted here.

We considered treatment functions of the form
\begin{equation}\label{eq:feedback_ansatz}
 u(t)\,=\,u_{\textrm{b}}(t)\,\Phi\!\bigl(p(t)/p(0)\bigr)
\end{equation}
with $u_{\textrm{b}}$ equal to either the baseline \eqref{eq:orig} or the updated profile \eqref{eq:updated} of Section \ref{sec:constraineddose}, and $\Phi:\mathbb{R}_{+}\to\mathbb{R}_{+}$ a suitable smooth cutoff function normalised by $\Phi(1)=1$, so that at $t=0$ the modulated dosing coincides with the baseline.

The dosing thus responds to the relative tumour burden $\rho(t)\equiv p(t)/p(0)$, with the baseline size $p(0)$ serving as a fixed patient-specific reference, which is the argument of $\Phi$ throughout.

The perturbative-smallness requirement of Section \ref{sec:reparam} was implemented as
\begin{equation}\label{eq:Phi_bound}
 1-\varepsilon\,\leqslant\,\Phi(\rho)\,\leqslant\,1+\varepsilon\qquad\forall\,\rho>0\,,
\end{equation}
 for an operationally chosen $\varepsilon$ with $0<\varepsilon\ll 1$, ensuring that $u(t)$ differs from $u_{\textrm{b}}(t)$ by a multiplicative factor of at most $1\pm\varepsilon$, uniformly in $t$ and in the realised trajectory, and in particular remains non-negative. The 12 parameters entering \eqref{model1}-\eqref{model3} were optimised in \cite{MancaEtAl2026} against open-loop trajectories, and their re-use in \eqref{eq:feedback_ansatz} is legitimate in the perturbative regime \eqref{eq:Phi_bound}.

\begin{figure}[h!]
    \centering
    \includegraphics[width=7cm]{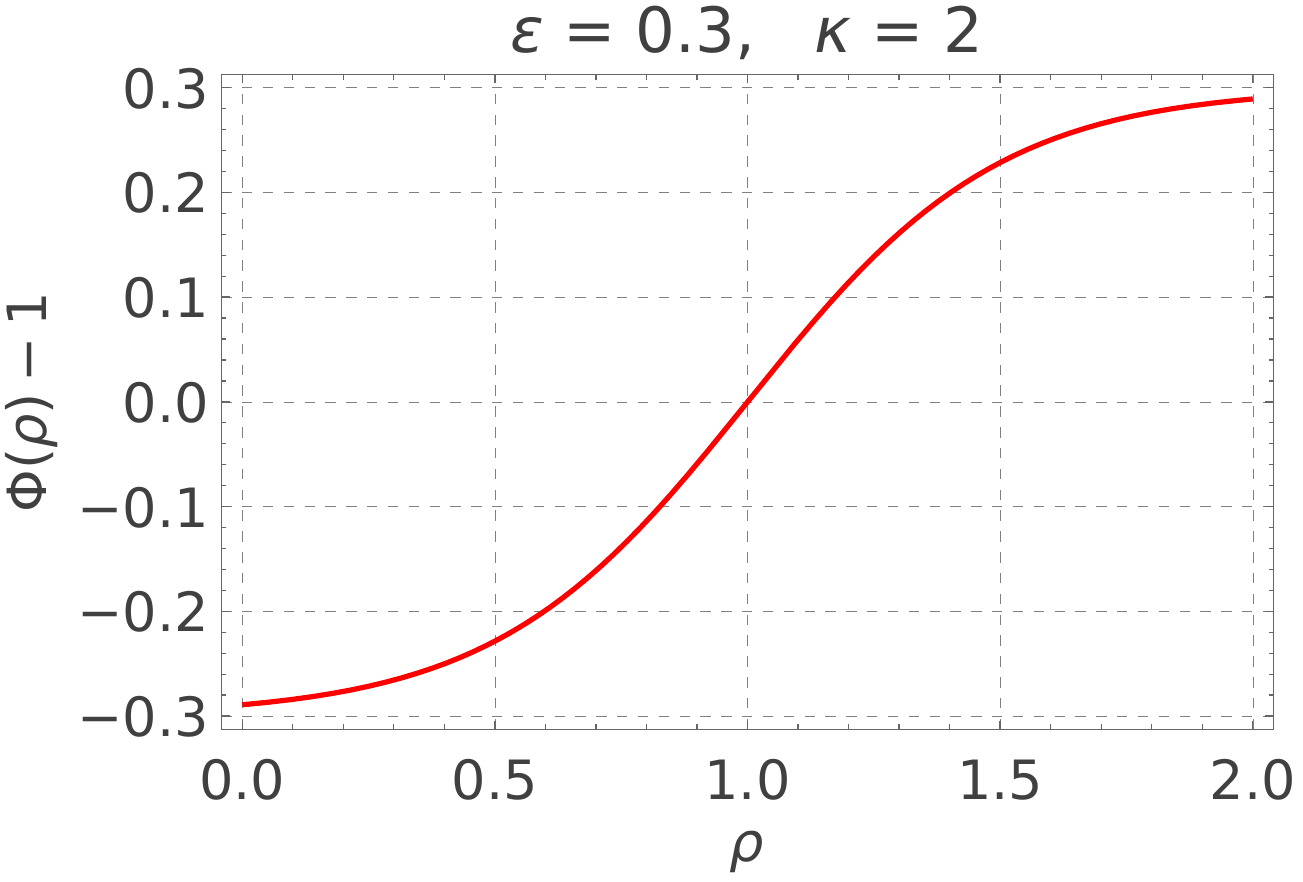}
    \includegraphics[width=7cm]{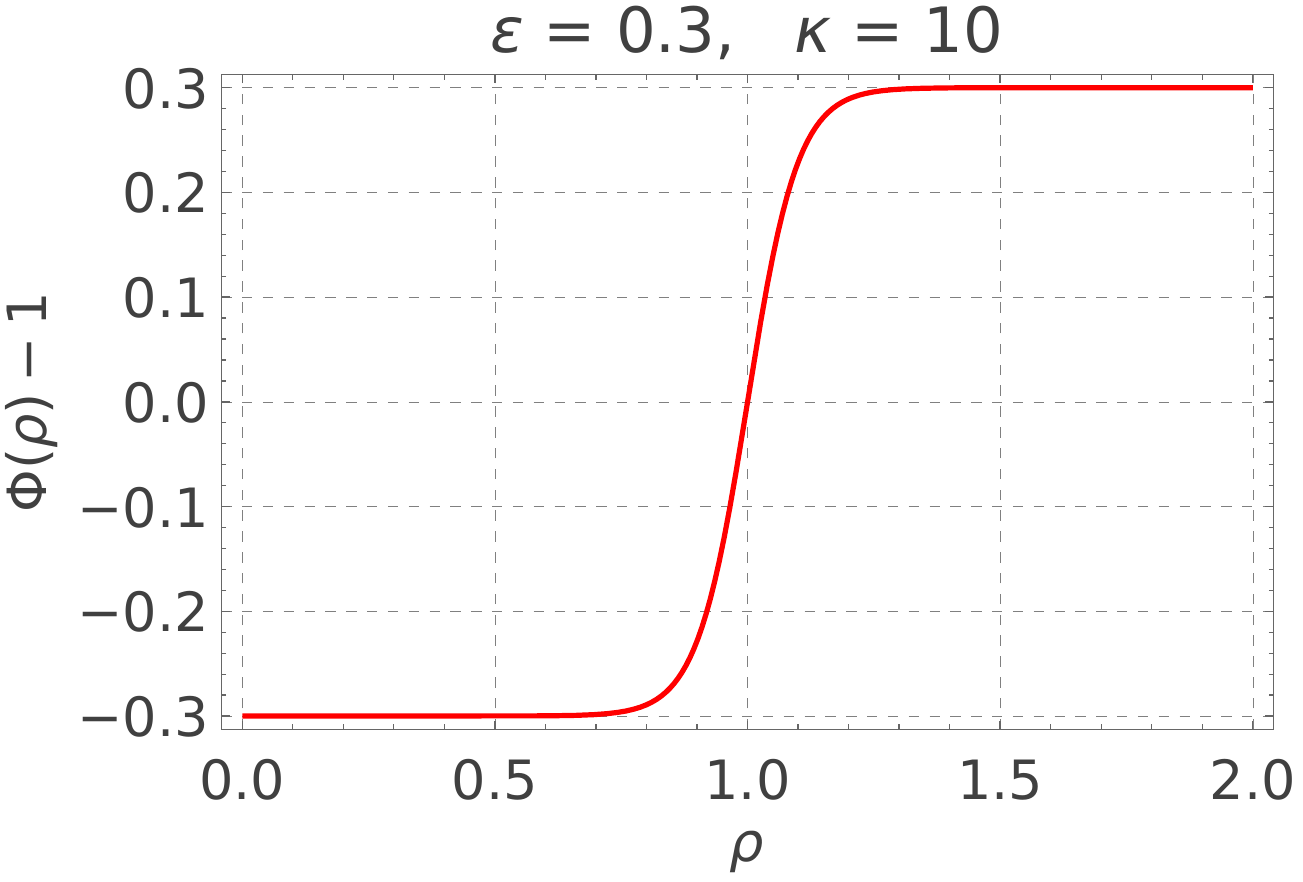}
    \caption{\small The cutoff function $\Phi(\rho)$ of \eqref{eq:Phi_tanh},
    as a function of the relative tumour burden $\rho=p(t)/p(0)$, at $\varepsilon=0.3$.
    Left panel: $\kappa=2$. Right panel: $\kappa=10$.
    In both panels $\Phi(1)=1$ and $\Phi-1$ increases monotonically between the bounds
    $-\varepsilon$ and $+\varepsilon$ of \eqref{eq:Phi_bound}:
    the larger $\kappa$, the steeper the transition around $\rho=1$. \normalsize}
    \label{fig:Phi_kappa}
\end{figure}

 As a minimally parametrised family satisfying \eqref{eq:Phi_bound} and $\Phi(1)=1$ we used
\begin{equation}\label{eq:Phi_tanh}
 \Phi(\rho)\,\equiv\,1+\varepsilon\,\tanh\bigl(\kappa(\rho-1)\bigr)\,,\qquad\kappa\in\mathbb{R}\,.
\end{equation}
The function is smooth and monotone (Figure \ref{fig:Phi_kappa}), so that \eqref{eq:feedback_ansatz} defines a well-posed perturbation of \eqref{model1}-\eqref{model3} preserving existence, uniqueness, and smooth dependence on the feedback parameters. Saturation at large $|\kappa(\rho-1)|$ keeps $u(t)$ bounded even when the tumour burden deviates substantially from $p(0)$. The open-loop baseline is recovered in the limits $\varepsilon\to 0$ and $\kappa\to 0$.

We restricted the analysis to $\kappa>0$, which reinforces dosing when the tumour is growing ($p(t)>p(0)$) and reduces it when the tumour is shrinking: this is the direction aligned with the $\varphi_1 p u$ and $\varphi_2 q u$ damping terms in \eqref{model1}-\eqref{model2}, which are most effective when $p$ and $q$ are largest. The opposite direction $\kappa<0$ corresponds to adaptive-therapy protocols based on clonal competition, a mechanism not resolved by \eqref{model1}-\eqref{model3}, and is therefore outside the scope of the present framework. The magnitude of $\kappa$ controls the sharpness of the transition around $\rho=1$.

The cumulative exposure associated with \eqref{eq:feedback_ansatz} depends on the realised trajectory and is not known in closed form. However, from \eqref{eq:feedback_ansatz}, \eqref{eq:Phi_bound}, and the non-negativity of $u_{\textrm{b}}$,
\begin{equation}\label{eq:DeltaTDE_feedback}
 \Delta\mathrm{TDE}\;\equiv\; \mathrm{TDE}[u]\,-\,\mathrm{TDE}[u_{\textrm{b}}]\;=\;\int_0^{T_{\textrm{tr}}}u_{\textrm{b}}(t)\bigl[\Phi(p(t)/p(0))-1\bigr]\,\ud t\,,
\end{equation}
whence
\begin{equation}\label{eq:DeltaTDE_feedback_bound}
 \frac{\,|\Delta\mathrm{TDE}|\,}{\;\mathrm{TDE}[u_{\textrm{b}}]\;}\,\leqslant\,\varepsilon\,.
\end{equation}
The ansatz \eqref{eq:feedback_ansatz} is therefore approximately TDE-preserving in the same perturbative sense as in Section \ref{sec:constraineddose}, as indeed planned for all strategies of Section \ref{sec:reparam}: $\varepsilon$ quantifies the magnitude of the perturbation.

\begin{figure}[h!]
 \begin{adjustwidth}{-1.8cm}{0cm}
    \centering
    \begin{minipage}[t]{0.49\linewidth}
        \centering
        \includegraphics[width=\linewidth]{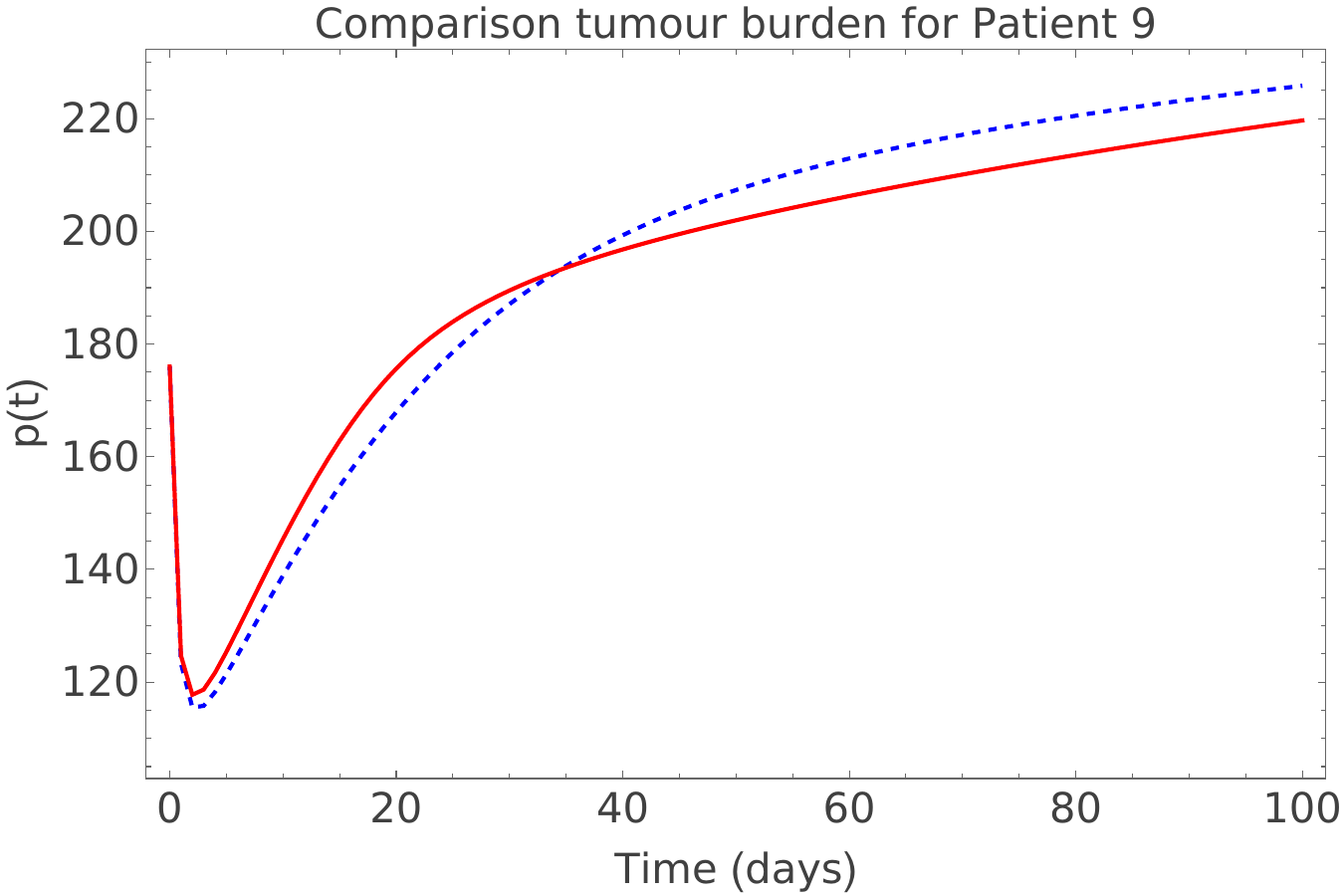}
    \end{minipage}
    \hfill
    \begin{minipage}[t]{0.49\linewidth}
        \centering
        \includegraphics[width=\linewidth]{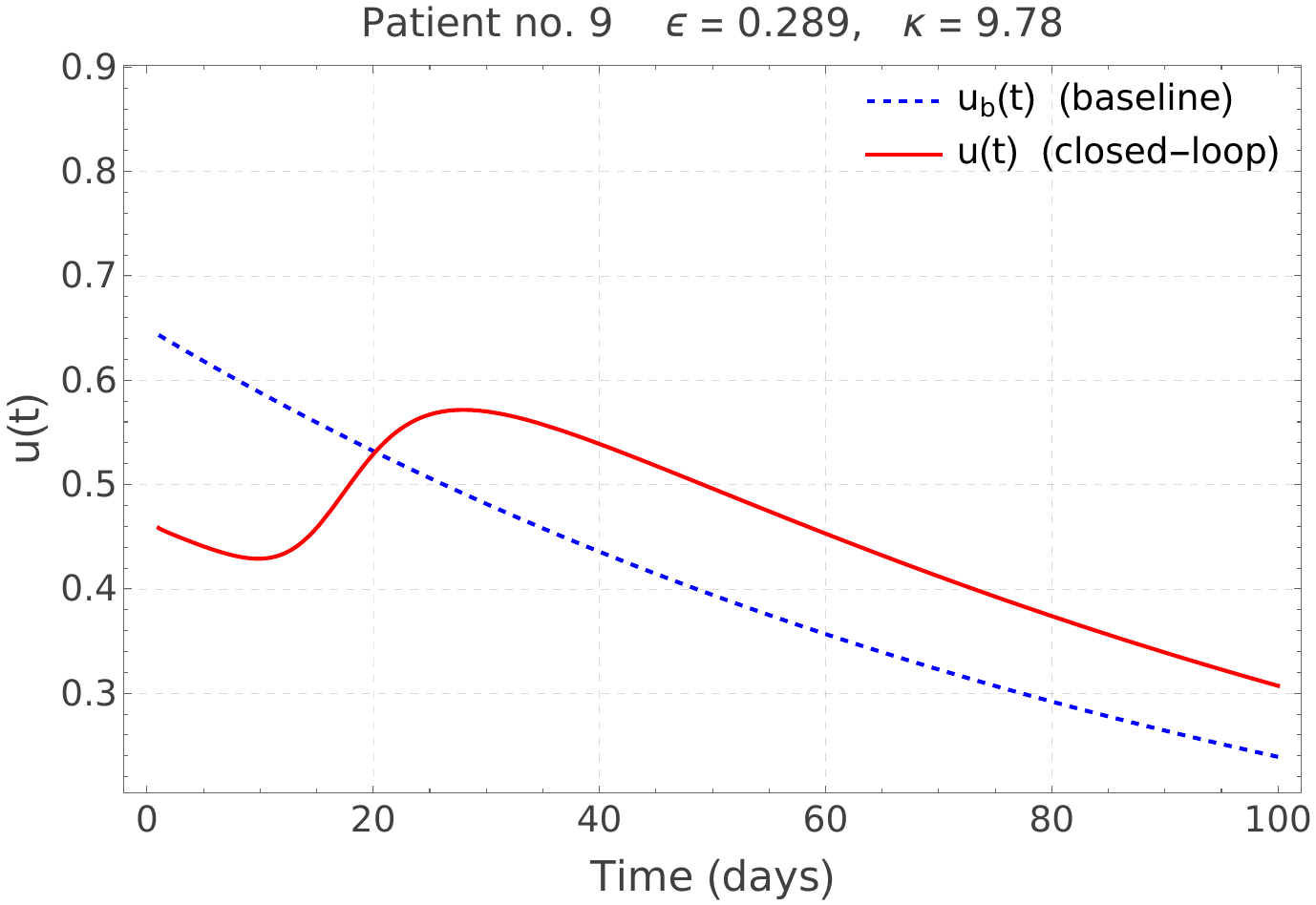}
    \end{minipage}
    \caption{\small Closed-loop dynamics for the representative PD patient 9, under the optimised feedback parameters $\varepsilon=0.289$, $\kappa=9.78$ (see Table \ref{tab:pfs_closedloop}). Left panel: predicted tumour burden evolution $p(t)$. Right panel: comparison of the optimised closed-loop treatment function $u(t)$ with the clinical baseline $u_{\textrm{b}}(t)$ of \eqref{eq:orig}. \normalsize}
    \label{fig:adaptive_treatment_pt9}
 \end{adjustwidth}
\end{figure}

 The result of this procedure for $N = 2000$ admissible random pairs $(\varepsilon,\kappa)$ is reported in Table \ref{tab:pfs_closedloop} and Figure \ref{fig:adaptive_treatment_pt9}.

\begin{table}[t!]
\centering
\begin{tabular}{c|cc|cc}
\hline
\textbf{Patient no.} & \makecell{\textbf{PFS at assessment}\\\textbf{(days)}} & \makecell{\textbf{Updated PFS}\\\textbf{(days)}} & \textbf{Optimal $\varepsilon$} & \textbf{Optimal $\kappa$} \\
\hline
1  & 60 & 84 & 0.296 & 9.54 \\
2  & 56 & 57 & 0.108 & 9.86 \\
3  & 56 & 56 & 0.000 & 8.93 \\
4  & 56 & 58 & 0.258 & 9.97 \\
5  & 57 & 69 & 0.299 & 9.98 \\
6  & 60 & 80 & 0.288 & 9.67 \\
7  & 58 & 66 & 0.282 & 10.00 \\
8  & 56 & 60 & 0.258 & 9.97 \\
9  & 57 & 74 & 0.289 & 9.78 \\
10 & 56 & 58 & 0.203 & 9.64 \\
11 & 56 & 57 & 0.146 & 9.82 \\
12 & 55 & 70 & 0.291 & 9.61 \\
13 & 57 & 57 & 0.000 & 8.93 \\
14 & 57 & 59 & 0.253 & 9.86 \\
15 & 56 & 67 & 0.299 & 9.98 \\
16 & 57 & 70 & 0.299 & 9.98 \\
17 & 56 & 59 & 0.253 & 9.86 \\
18 & 75 & 97 & 0.293 & 9.50 \\
\hline
\end{tabular}
\medskip
\caption{\small Patient-by-patient PFS optimisation results under the closed-loop feedback ansatz \eqref{eq:feedback_ansatz} and \eqref{eq:Phi_tanh}, at fixed clinical baseline \eqref{eq:orig}. The feedback parameters were sampled in $\varepsilon\in(0,0.3]$ and $\kappa\in(0,10]$, with 2000 random samplings. \normalsize}
\label{tab:pfs_closedloop}
\end{table}

 The model predicted, for sixteen of the eighteen PD patients, a PFS extension under the closed-loop feedback, ranging from $1$ to $24$ days (roughly $2\%$ to $40\%$ of the clinical PFS), with an average extension across the responsive subgroup of approximately $10$ days. The two non-responsive patients, nos.~3 and 13, retain their clinical PFS and sit at negligible values of $\varepsilon$, of order $10^{-4}$: the optimisation found no admissible feedback that strictly improves their PFS, and the reported value of $\kappa$ for these rows carries no meaning.

 The qualitative pattern of the closed-loop tumour evolution and the optimised treatment functions is the same across all patients (Figure \ref{fig:adaptive_treatment_pt9}): $u(t)$ lies below $u_{\textrm{b}}(t)$ during the initial metronomic phase and above it during the later regrowth phase, with the $\tanh$ acting essentially as a switch between the two regimes when $p(t)=p(0)$. The closed-loop dosing redirects cumulative exposure from the shrinkage phase to the regrowth phase while remaining within the pointwise envelope $[1-\varepsilon,1+\varepsilon]\cdot u_{\textrm{b}}(t)$.

   In our simulation the optimiser saturated the upper boundary of the admissibility box for the large majority of responsive patients, with $\kappa\geqslant 9.3$ (within $7\%$ of $\kappa_{\max}=10$) in all sixteen cases and $\varepsilon\geqslant 0.291$ (within $3\%$ of $\varepsilon_{\max}=0.3$) in six cases.

  The value $\varepsilon_{\max}=0.3$ adopted here is generous with respect to the toxicity cap: by \eqref{eq:DeltaTDE_feedback_bound} it admits $|\Delta\mathrm{TDE}|/\mathrm{TDE}[u_{\textrm{b}}]$ up to $30\%$, which stretches the perturbative regime to its limit.
    This was a deliberate operational choice, aimed at magnifying the effect on the visual output; the qualitative picture is insensitive to this choice.

\begin{figure}[h!]
    \centering
    \includegraphics[width=9cm]{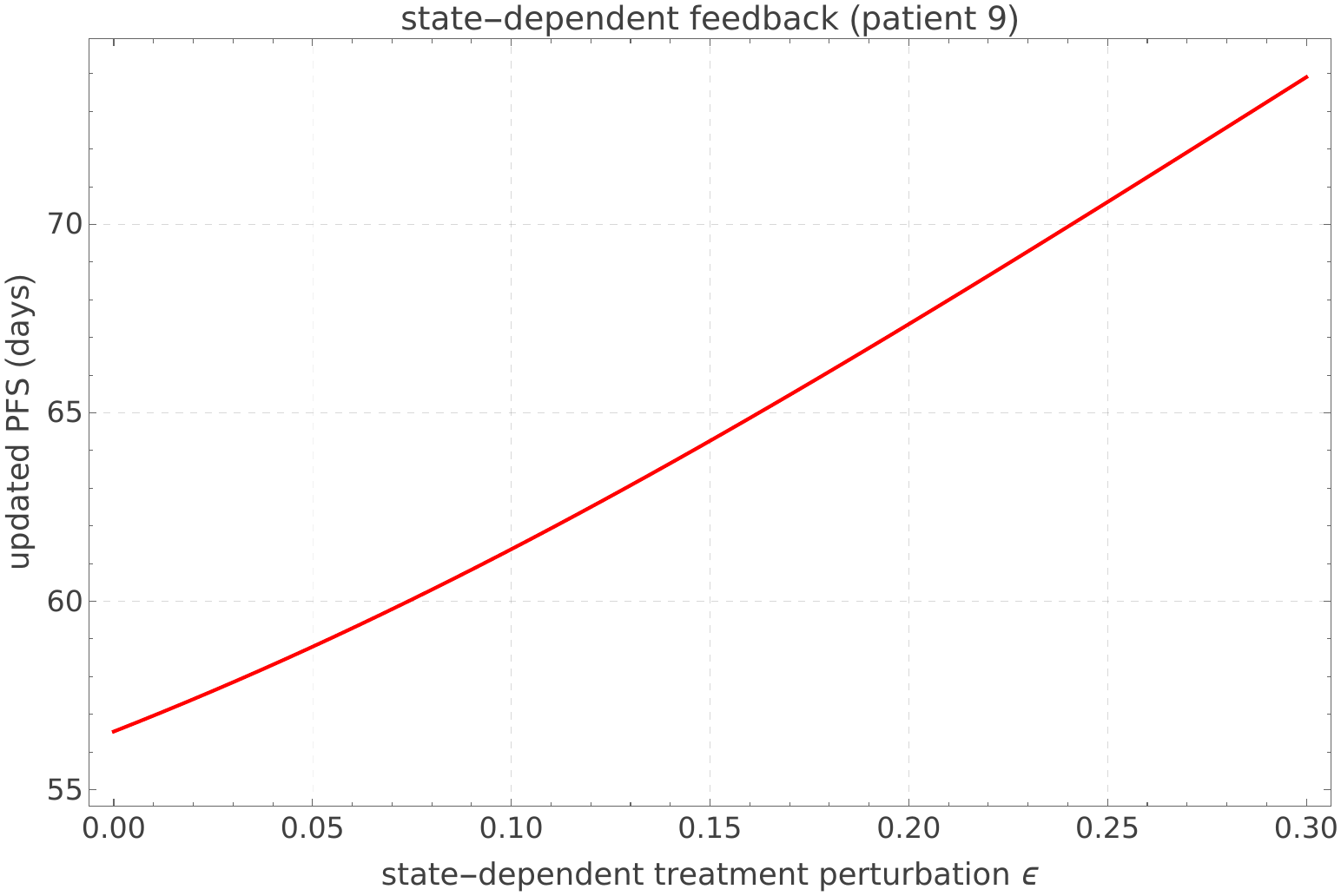}
    \caption{\small Updated PFS of the representative PD patient 9 under the closed-loop treatment function \eqref{eq:feedback_ansatz}, as a function of the amplitude $\varepsilon$ imposed as an external input, with the optimisation left in $\kappa$ only. The PFS is recorded as the real time at which $p(t)$ first reaches $1.2\,p(0)$. \normalsize}
    \label{fig:feedback_eps}
\end{figure}

  As a control analysis we confirmed numerically for each patient the monotone increasing dependence of the updated PFS on increasing values of $\varepsilon\in(0,0.3]$ in the closed-loop treatment function \eqref{eq:feedback_ansatz}, now making $\varepsilon$ an external input, and leaving the optimisation in $\kappa$ only.
  The increase in all patients proved to be slightly faster than linear and consistent with Table \ref{tab:pfs_closedloop} and with the qualitative super-linear behaviour of Figure \ref{fig:Uevol_PFStimes}. The result for a representative patient is displayed in Figure \ref{fig:feedback_eps}.

  In conclusion, letting the dosing respond to the realised tumour burden, within the toxicity cap set by \eqref{eq:Phi_bound}, extends the predicted PFS at approximately preserved total dose exposure. The specific form \eqref{eq:Phi_tanh} of $\Phi$ is an ad hoc probe, not a preferred choice: any bounded $\Phi$ compatible with \eqref{eq:Phi_bound} would yield the same qualitative picture, and the magnitude of the PFS gains is governed by the size $\varepsilon$ of the admissible window rather than by the shape of $\Phi$ inside it.

 \section{Small-amplitude temporal modulation}\label{sec:modulation}

  Next, we considered perturbations of the baseline treatment function $u_{\textrm{b}}$ from \eqref{eq:orig} and \eqref{eq:updated} of the form
\begin{equation}\label{eq:uTmodulated}
 u(t)\,=\,u_{\mathrm{b}}(t)\,\bigl[\,1+\varepsilon\sin(2\pi t/T_{\mathrm{mod}})\,\bigr]\,,\qquad \varepsilon\ll 1\,,
\end{equation}
 on a whole range of modulation periods $T_{\mathrm{mod}}$.

 The modulation \eqref{eq:uTmodulated} is introduced as a mathematical probe of the system's sensitivity to the temporal rhythm of the dosing, with no claim to a specific biological mechanism. One might be tempted to read $T_{\mathrm{mod}}$ as a chronopharmacological timescale -- aligning administration with circadian rhythms of drug metabolism and tumour-cell proliferation -- but the present model does not resolve circadian dynamics, and no such mechanistic interpretation is supported here.

 The modulation factor $1+\varepsilon\sin(2\pi t/T_{\mathrm{mod}})$ in \eqref{eq:uTmodulated} is continuous on $[0,T_{\textrm{tr}}]$ and is applied uniformly across both the bolus and the metronomic phases, including the bolus window $t\leqslant 1$. Consequently the modulated function $u(t)$ inherits the single jump discontinuity of $u_{\textrm{b}}$ at the bolus-to-metronomic transition $t=1$ -- there rescaled by the factor $1+\varepsilon\sin(2\pi/T_{\mathrm{mod}})$ -- and introduces no new discontinuity; the jump at $t=1$ is treated in the numerical integration exactly as for the open-loop profiles of Sections \ref{sec:incresdostest}-\ref{sec:constraineddose}.

 Since the integral of $\sin(2\pi t/T_{\mathrm{mod}})$ over a full period vanishes, the modulation \eqref{eq:uTmodulated} preserves the total dose exposure up to boundary corrections of order $\varepsilon\,T_{\mathrm{mod}}/T_{\mathrm{tr}}$, and is therefore approximately TDE-preserving in the regime of small $T_{\mathrm{mod}}$.

 Explicitly, the change in total dose exposure induced by the modulation \eqref{eq:uTmodulated} is
 \begin{equation}\label{eq:DeltaTDE}
  \begin{split}
    \Delta\mathrm{TDE}\;\equiv\;\mathrm{TDE}[u]-\mathrm{TDE}[u_{\textrm{b}}]\;&=\;\varepsilon\int_0^{T_{\textrm{tr}}}u_{\textrm{b}}(t)\,\sin(2\pi t/T_{\textrm{mod}})\,\ud t \\
    &=\;\varepsilon\,(I_{\textrm{bol}}+I_{\textrm{met}})\,,
  \end{split}
 \end{equation}
 with bolus and metronomic contributions given respectively by
 \begin{equation}\label{eq:Ibol}
  I_{\textrm{bol}}\;\equiv\;\int_0^1 u_1\,\sin(2\pi t/T_{\textrm{mod}})\,\ud t
  \;=\;\frac{T_{\textrm{mod}}\,u_1}{2\pi}\bigl(1-\cos(2\pi/T_{\textrm{mod}})\bigr)
 \end{equation}
 and
  \begin{equation}\label{eq:Imet}
  \begin{split}
    I_{\textrm{met}}\;&\equiv\;\int_1^{T_{\textrm{tr}}}U\,e^{-t/\tau}\sin(2\pi t/T_{\textrm{mod}})\,\ud t \\
    &=\;\frac{U\,T_{\textrm{mod}}\,\tau}{\,T_{\textrm{mod}}^2+4\pi^2\tau^2\,}\,\Bigl\{\,\mathcal{S}(1)-e^{-(T_{\textrm{tr}}-1)/\tau}\,\mathcal{S}(T_{\textrm{tr}})\,\Bigr\}\,e^{-1/\tau}\,,
  \end{split}
  \end{equation}
 having set
  \begin{equation}
  \mathcal{S}(s)\;=\;T_{\textrm{mod}}\sin(2\pi s/T_{\textrm{mod}})+2\pi\tau\cos(2\pi s/T_{\textrm{mod}})\,.
 \end{equation}
 The quantities \eqref{eq:Ibol} and \eqref{eq:Imet} are bounded and oscillatory in $T_{\textrm{mod}}$. In the \emph{short-period regime}
 \begin{equation}
  T_{\textrm{mod}}\,\ll\,\tau\qquad\textrm{and}\qquad T_{\textrm{mod}}\,\ll\, T_{\textrm{tr}}
 \end{equation}
 one finds
  \begin{equation}\label{eq:shortper}
  |I_{\textrm{bol}}|\;\leqslant\;\frac{T_{\textrm{mod}}\,u_1}{\pi}\,,\qquad
  |I_{\textrm{met}}|\;\leqslant\;\frac{T_{\textrm{mod}}\,U\,e^{-1/\tau}}{2\pi}\bigl(1+e^{-(T_{\textrm{tr}}-1)/\tau}\bigr)\,,
 \end{equation}
 which are both $O(T_{\textrm{mod}})$. Thus
 \begin{equation}\label{eq:DeltaTDE_short}
  |\Delta\mathrm{TDE}|\;=\;O\!\left(\varepsilon\,T_{\textrm{mod}}\right)\qquad\text{as }T_{\textrm{mod}}\to 0\,,
 \end{equation}
 and
 \begin{equation}\label{eq:DeltaTDE_rel}
  \frac{|\Delta\mathrm{TDE}|}{\;\mathrm{TDE}[u_{\textrm{b}}]\;}\;=\;O\!\left(\varepsilon\,\frac{T_{\textrm{mod}}}{T_{\textrm{tr}}}\right).
 \end{equation}
 When the modulation period is much shorter than the characteristic scales of $u_{\textrm{b}}$, the oscillations average out over the bulk of the interval $[0,T_{\textrm{tr}}]$, and the residual of order $\varepsilon\,T_{\textrm{mod}}$ originates from the endpoint $t=T_{\textrm{tr}}$ and from the jump of $u_{\textrm{b}}$ at $t=1$.

 A convenient technical change was made, for the numerical implementation of \eqref{eq:uTmodulated}, concerning the detection of the PFS, identified here as the real-valued first-passage time
\begin{equation}\label{eq:continuumPFS}
 t^{\ast}\,=\,\min\{t\in(0,T_{\textrm{tr}}]:\,p(t)=1.2\,p(0)\}\,,
\end{equation}
in contrast with the integer-day rule adopted in Sections \ref{sec:incresdostest}-\ref{sec:feedback}.
The reason is that, by \eqref{eq:DeltaTDE_rel}, the PFS response to the modulation is itself of order $\varepsilon\,T_{\textrm{mod}}/T_{\textrm{tr}}$, and therefore potentially sub-day for $\varepsilon\ll 1$: an integer-day detector would discretise the signal below its natural resolution and generate spurious sawtooth structure unrelated to the dynamics. Eq.~\eqref{eq:continuumPFS} was computed by bracketed numerical root-finding on the integrated trajectory.

 \begin{figure}[h!]
    \centering
    \includegraphics[width=9cm]{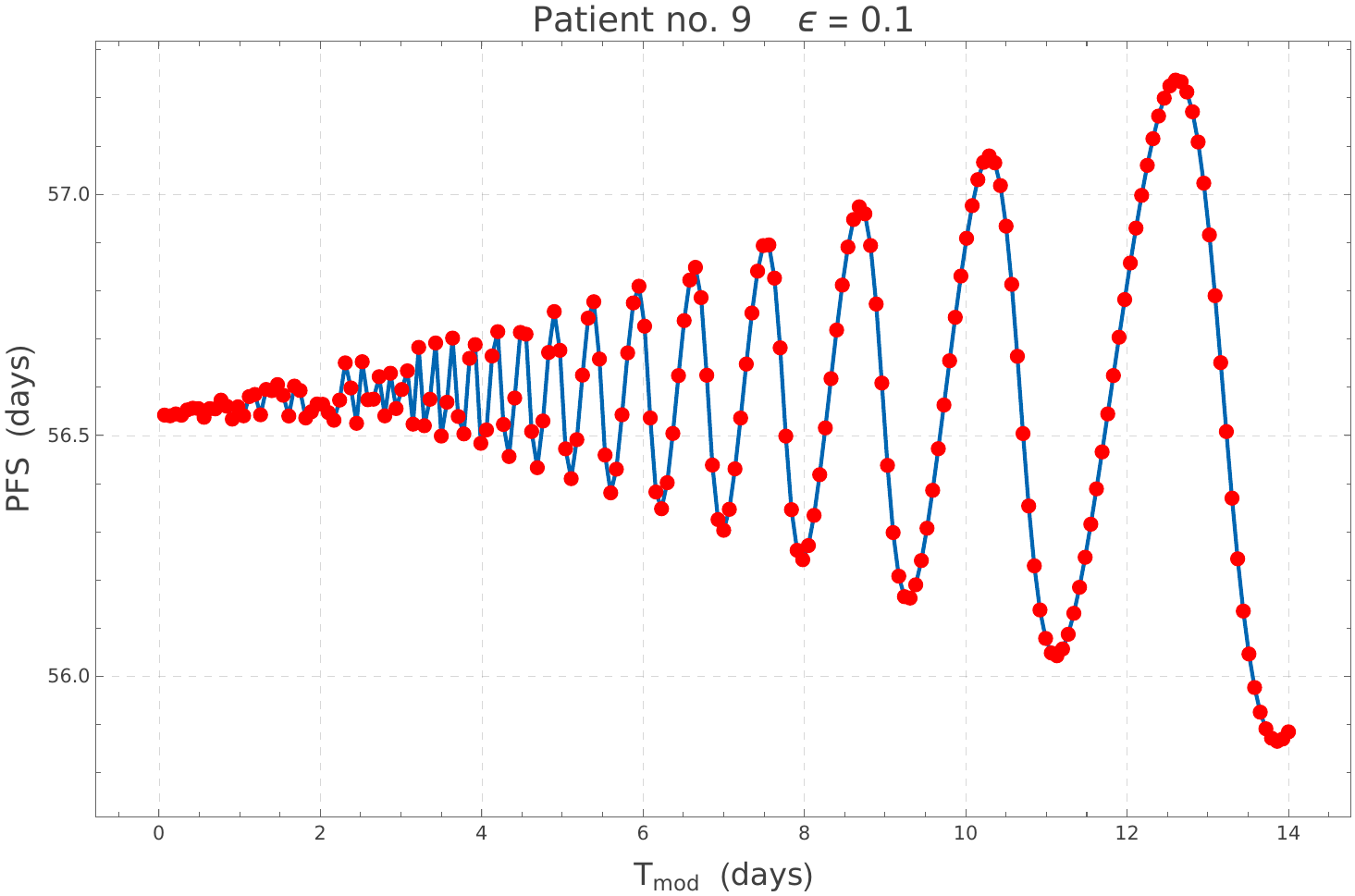}
    \caption{\small Predicted progression-free survival (PFS) of the representative PD patient 9, detected as the continuous first-passage time \eqref{eq:continuumPFS}, as a function of the modulation period $T_{\textrm{mod}}$ of the treatment function \eqref{eq:uTmodulated}. Modulation amplitude $\varepsilon=0.1$, $T_{\textrm{mod}}\in(0,\,14]$ days sampled on a grid of $M=200$ points. For $T_{\textrm{mod}}<3$ days the grid is too coarse to resolve the oscillation. \normalsize}
    \label{fig:PFSmodulation}
\end{figure}

Figure \ref{fig:PFSmodulation} shows the predicted PFS of the representative PD patient 9 as a function of $T_{\textrm{mod}}$, at $\varepsilon=0.1$. At the shortest periods the modulation averaged out, and the PFS approached its unperturbed value of $56.5$ days, obtained from \eqref{model1}-\eqref{model3} under the baseline treatment function \eqref{eq:orig}. As $T_{\textrm{mod}}$ increased, the PFS oscillated about this value, with an amplitude that grew with $T_{\textrm{mod}}$, as the order of magnitude $\varepsilon\,T_{\textrm{mod}}/T_{\textrm{tr}}$ of \eqref{eq:DeltaTDE_rel} does: at the longest periods the PFS ranged between about $55.9$ and $57.2$ days. The maxima occurred where the $56.5$ days of the unperturbed PFS contained about a half-integer number of modulation periods (e.g.~$4.5$ periods at $T_{\textrm{mod}}\simeq 12.6$ days), so that the last half-period of this interval was one of increased dose, and the minima where they contained about an integer number of periods (e.g.~$5$ periods at $T_{\textrm{mod}}\simeq 11.1$ days), so that the last half-period was one of reduced dose. In each of the 18 PD patients the PFS oscillated as $T_{\textrm{mod}}$ varied, with an amplitude that grew with $T_{\textrm{mod}}$ and differed from patient to patient.

 \medskip

 In summary, a small-amplitude sinusoidal modulation of the baseline treatment function left the mean PFS of the PD patients essentially unchanged, and made it oscillate with $T_{\textrm{mod}}$ by sub-day to few-day amounts, without a systematic extension: within the modelling framework adopted, periodic modulation of the dosing did not prove a useful optimisation lever at fixed total dose exposure.

%  \begin{figure}[h!]
%  \begin{adjustwidth}{-1.8cm}{0cm}
%     \centering
%     \includegraphics[width=14.5cm]{PFSmodulationEpsBig}
%     \caption{\small Same quantities as in Figure \ref{fig:PFSmodulation}, computed at $\varepsilon=1$, outside the strict perturbative regime of \eqref{eq:DeltaTDE_rel}. The amplitude of the oscillations is amplified by approximately a factor of ten with respect to $\varepsilon=0.1$ while the qualitative structure (linear envelope in $T_{\textrm{mod}}$, commensurability spectrum, no systematic drift) is preserved. This confirms \emph{a posteriori} that $\varepsilon=0.1$ lies in the linear-response regime. \normalsize}
%     \label{fig:PFSmodulationEpsBig}
% \end{adjustwidth}
% \end{figure}

 \section{Two-day bolus splitting}\label{sec:splitting}

The protocols of Sections \ref{sec:constraineddose}--\ref{sec:modulation} leave the initial bolus confined to the first day of treatment, in accordance with constraint 4 of Section \ref{sec:reparam}. The present strategy relaxes that constraint in the mildest possible way: the amount $u_1$ of the bolus is unchanged, and only its timing is varied, a fraction of it being deferred from day 1 to day 2.

We considered treatment functions of the form
\begin{equation}\label{eq:usplit}
 u_s(t)\,=\,
 \begin{cases}
  \, (1-s)\,u_1 & \quad\textrm{for $0\leqslant t\leqslant 1$}\,, \\
  \, s\,u_1+U\,e^{-t/\tau} & \quad\textrm{for $1<t\leqslant 2$}\,, \\
  \, U\,e^{-t/\tau} & \quad\textrm{for $t>2$}\,,
 \end{cases}
 \qquad s\in[0,1]\,,
\end{equation}
with $u_1=2$, $U=0.65$, $\tau=100$ the clinical values of \eqref{eq:orig}. The splitting parameter $s$ is the fraction of the day-1 bolus moved to day 2; the metronomic taper starts at the end of day 1 as in \eqref{eq:orig}, so that $s=0$ is the clinical protocol and $s=1$ delivers the whole bolus on day 2, superimposed on the first day of the metronomic phase. The total dose exposure is independent of $s$:
\begin{equation}\label{eq:TDEsplit}
 \mathrm{TDE}[u_s]\,=\,(1-s)\,u_1+s\,u_1+\int_1^{+\infty}U\,e^{-t/\tau}\,\ud t\,=\,u_1+\tau\,U\,e^{-1/\tau}\,=\,\mathrm{TDE}[u_{\textrm{b}}]\,,
\end{equation}
so that, unlike the strategies of Sections \ref{sec:feedback} and \ref{sec:modulation}, the splitting preserves the cumulative exposure exactly, with no residual of order $\varepsilon$.

For each of the 18 PD patients and for $100$ equispaced values of $s$ in $[0,1]$, the trajectory $p(t)$ was integrated from \eqref{model1}-\eqref{model3} with the treatment function \eqref{eq:usplit} and the patient-specific parameters and initial data of \cite{MancaEtAl2026}, and the PFS was detected as the continuous first-passage time $t^{\ast}(s)$ of \eqref{eq:continuumPFS}, for the same reason as in Section \ref{sec:modulation}: the response to the splitting turns out to be sub-day, and an integer-day detector would not resolve it. The optimal splitting $s^{\ast}$ is the value maximising $t^{\ast}(s)$ on the grid, the smallest such value being taken when the maximum is attained at several grid points.

The result is reported in Table \ref{tab:pfs_splitting}.

\begin{table}[t!]
\centering
\begin{tabular}{c|c|c|c}
\hline
\textbf{Patient no.} & \makecell{\textbf{PFS at assessment}\\\textbf{(days)}} & \makecell{\textbf{Optimal}\\\textbf{splitting} $s^{\ast}$} & \makecell{\textbf{Updated PFS}\\\textbf{(days)}} \\
\hline
1  & 60 & 1 & 59.17 \\
2  & 56 & 0 & 55.77 \\
3  & 56 & 0 & 55.86 \\
4  & 56 & 0 & 55.92 \\
5  & 57 & 0 & 56.40 \\
6  & 60 & 0 & 59.70 \\
7  & 58 & 0 & 57.33 \\
8  & 56 & 0 & 55.93 \\
9  & 57 & 0 & 56.54 \\
10 & 56 & 0 & 55.77 \\
11 & 56 & 0 & 55.86 \\
12 & 55 & 0 & 54.29 \\
13 & 57 & 0 & 56.21 \\
14 & 57 & 0 & 56.26 \\
15 & 56 & 0 & 55.76 \\
16 & 57 & 0 & 56.45 \\
17 & 56 & 0 & 55.81 \\
18 & 75 & 0 & 74.70 \\
\hline
\end{tabular}
\medskip
\caption{\small Patient-by-patient PFS optimisation under the two-day bolus splitting \eqref{eq:usplit}: clinical PFS (integer-day rule, as in Table \ref{tab:pfs_optimisation}), optimal splitting $s^{\ast}$ on the grid of $100$ points, and the continuous first-passage time $t^{\ast}(s^{\ast})$ of \eqref{eq:continuumPFS} at the optimum. \normalsize}
\label{tab:pfs_splitting}
\end{table}

The PFS is essentially insensitive to the splitting. On the grid every $t^{\ast}(s)$ is monotone in $s$: non-increasing for patients 2-18, so that the optimum is the clinical value $s^{\ast}=0$, and non-decreasing for patient 1, with a total increase of $0.001$ days, so that the optimum is $s^{\ast}=1$. For 17 patients, therefore, no splitting is the best strategy.

The smallness of the effect is explained within the model. The bolus of \eqref{eq:orig} enters \eqref{model1}-\eqref{model3} only through the three terms $-\varphi_1 pu$, $-\varphi_2 qu$, $+\varphi_3 ru$ over a single day, with $\varphi_1\leqslant 0.01$ across the cohort (Table \ref{tab:parameter_ranges}), and it accounts for $u_1=2$ of the $66.35$ units of total dose exposure \eqref{eq:doseconstraint}. Moving a fraction of the bolus one day later, as in \eqref{eq:usplit}, changed the PFS, for patients 2-18 (Table \ref{tab:pfs_splitting}), in the direction stated in constraint 1 of Section \ref{sec:reparam}: the damping term $\varphi_1 pu$ is proportional to $p$, which was larger on day 1 than on day 2 for every patient (dashed lines in Figure \ref{fig:optimised_evolutions}), so that the dose moved to day 2 had a smaller direct effect on the tumour.

The two-day splitting therefore displaces at most $2$ of the $66.35$ units of dose, by one day only: this is why the PFS was essentially insensitive to it.

 This is in contrast with the two strategies that did extend the PFS. Both changed the dose by far more, and for far longer:
\begin{itemize}
 \item Strategy 1 (Section \ref{sec:constraineddose}) gave a larger metronomic dose on every day up to day $81$-$94$ (as detailed below), with an amplitude $23\%$ to $37\%$ above the clinical one;
 \item Strategy 2 (Section \ref{sec:feedback}) lowered or raised the dose for as long as the tumour burden stayed below or above $p(0)$.
\end{itemize}

 Regarding the claim for Strategy 1, which raised the metronomic amplitude $U$ by $23\%$ to $37\%$ (from $0.65$ to $0.80$-$0.89$, Table \ref{tab:parameter_ranges2}) and shortened $\tau$ (through \eqref{eq:TDE}) at fixed exposure \eqref{eq:doseconstraint}, the total dose was unchanged, but it was redistributed in time. Consequently, the metronomic dose was, from a certain day on, smaller than the clinical metronomic dose of \eqref{eq:orig}. Explicitly, the day $t_0$ at which
the metronomic dose of \eqref{eq:updated} and the clinical dose of \eqref{eq:orig} coincided, namely $Ue^{-t_0/\tau}=0.65\,e^{-t_0/100}$, was given by
\[
t_0 \,=\, \ln(U/0.65)/(1/\tau-1/100)\,,
\]
and since $U>0.65$ and $\tau<100$, the metronomic dose of \eqref{eq:updated} was the larger before $t_0$ and the smaller after it. Computed with the $U$ and $\tau$ of each patient of Table \ref{tab:pfs_optimisation}, this day fell between day $81$ and day $94$ and, for every patient, \emph{after} the updated PFS of the same patient. For patient 9, for instance, $U=0.87$ and $\tau=76$ gave $t_0=92$ days, whereas the updated PFS was $67$ days.

\section{Internal-consistency control on the stable-disease cohort}\label{sec:sd_control}

\begin{table}[t!]
\centering
\begin{tabular}{c|ccc|ccc}
\hline
 & \multicolumn{3}{c|}{\textbf{$\max_{t}\,p(t)/p(0)$}} & \multicolumn{3}{c}{\textbf{$p(56)$}} \\
 \textbf{Patient} & \textbf{Baseline} & \textbf{Strat.\,1} & \textbf{Strat.\,2} & \textbf{Measured} & \textbf{Strat.\,1} & \textbf{Strat.\,2} \\
\hline
1  & 1.032 & 1.108 & 1.062 & 97  & 104.2 & 99.8  \\
2  & 1.023 & 1.053 & 1.025 & 89  & 91.6  & 89.2  \\
3  & 1.000 & 1.068 & 1.000 & 30  & 33.1  & 30    \\
4  & 1.021 & 1.054 & 1.024 & 48  & 49.5  & 48.1  \\
5  & 1.051 & 1.079 & 1.051 & 74  & 75.2  & 74    \\
6  & 1.000 & 1.000 & 1.000 & 27  & 27    & 27    \\
7  & 1.000 & 1.015 & 1.000 & 35  & 36.5  & 35    \\
8  & 1.071 & 1.104 & 1.071 & 45  & 46.4  & 45    \\
9  & 1.000 & 1.006 & 1.000 & 76  & 78.5  & 76    \\
10 & 1.038 & 1.121 & 1.055 & 109 & 117.7 & 110.8 \\
11 & 1.036 & 1.096 & 1.044 & 57  & 60.3  & 57.4  \\
12 & 1.032 & 1.093 & 1.052 & 65  & 68.8  & 66.3  \\
13 & 1.026 & 1.052 & 1.026 & 40  & 41    & 40    \\
\hline
\end{tabular}
\medskip
\caption{\small Tumour burden of the $13$ SD patients under Strategy~1 (re-parametrisation at fixed TDE, Section~\ref{sec:constraineddose}) and Strategy~2 (closed-loop feedback, Section~\ref{sec:feedback}): maximum relative burden $\max_{t}\,p(t)/p(0)$ over the eight-week window and day-$56$ burden $p(56)$. The relative burden is referred to the measured initial size $p(0)$, the baseline column giving the model trajectory under the clinical dose \eqref{eq:orig}; the $p(56)$ reference is the measured clinical value, reproduced by the baseline model to within $0.004$. The Strategy columns give the most adverse admissible reshaping located by Monte Carlo search ($N=2\times10^{4}$ triplets $(u_1,U,\tau)$ for Strategy~1, $N=2\times10^{3}$ pairs $(\varepsilon,\kappa)$ for Strategy~2).\normalsize}
\label{tab:sd_control}
\end{table}

As a control that the dose reshapings optimised on the PD cohort do not penalise the complementary SD cohort, Strategy~1 (fixed-TDE re-parametrisation, Section~\ref{sec:constraineddose}) and Strategy~2 (closed-loop feedback, Section~\ref{sec:feedback}) were applied to the $13$ stable-disease patients of \cite{MancaEtAl2026}, under the admissible windows and constraints of the PD optimisation.

On this cohort progression-free survival is undefined, the tumour burden never crossing the RECIST progression threshold within the observation window; the burden itself is therefore the control quantity.

Strategy~3 (small-amplitude modulation, Section~\ref{sec:modulation}) is excluded, its TDE-neutrality and absence of systematic drift being already established analytically there; Strategy~4 (two-day bolus splitting, Section~\ref{sec:splitting}) is excluded as well, its total dose exposure being exactly preserved by \eqref{eq:TDEsplit} and its effect on the trajectory being a sub-day rearrangement of the one-day bolus.

For each SD patient, integration started from the measured data $p(0),q(0),r(0)$, and the admissible parameter box was searched for the reshaping maximising the relative burden $\max_{t}\,p(t)/p(0)$ over the eight-week window; the day-$56$ burden $p(56)$ is reported against the measured value (Table~\ref{tab:sd_control}). Under both strategies every SD patient stays below the $1.20$ progression threshold, the worst-case relative burden reaching at most $1.121$ for Strategy~1 and $1.071$ for Strategy~2.
The corresponding $p(56)$ increases are small; no modification of the treatment function admitted by Strategy 1 or Strategy 2 drives a stable patient into progression.

\section{Conclusions}

We studied how reshaping the treatment function of a validated dynamical-system model of metronomic chemotherapy \cite{schattler2016,MancaEtAl2026} affects the predicted progression-free survival in metastatic gastrointestinal cancer, at approximately preserved total dose exposure and within a perturbative envelope of the baseline clinical dosing.
\begin{enumerate}
 \item[1.] The fixed-TDE (total dose exposure) re-parametrisation (Strategy~1) extended the predicted PFS by approximately $12\%$ on average across the PD cohort, the optimisation consistently favouring a more front-loaded taper (shorter $\tau$, larger $U$).
 \item[2.] The closed-loop feedback (Strategy~2), in which the dosing responds in real time to the relative tumour burden, produced the largest gains -- from $2\%$ to $40\%$ of the clinical PFS for sixteen of the eighteen PD patients -- with the optimum lying on the boundary of the admissible window.
 \item[3.] The small-amplitude sinusoidal modulation (Strategy~3) left the mean PFS invariant to leading order, inducing only sub-day to few-day oscillations governed by the commensurability of the modulation period with the PFS crossing time, and is not a useful optimisation lever at fixed total dose exposure.
 \item[4.] The two-day bolus splitting (Strategy~4), which defers a fraction of the initial bolus from day 1 to day 2 at exactly preserved total dose exposure, left the PFS unchanged to within one day for every PD patient, the clinical one-day bolus being optimal for seventeen of the eighteen: the splitting displaces at most $2$ of the $66.35$ units of dose, by one day only.
\end{enumerate}

For the two effective strategies one feature is common: at fixed cumulative exposure, both deliver a larger dose than the clinical protocol in the later regrowth phase up to progression, where the burden is larger and the $\varphi_1 p u$ and $\varphi_2 q u$ damping terms act most strongly. The closed-loop law takes this additional dose from the early shrinkage phase and realises the re-direction adaptively, tying the dosing to the patient-specific trajectory rather than to a fixed schedule. The re-parametrisation takes the additional dose from the days after day $81$-$94$, which follow the predicted progression of every patient (Section \ref{sec:splitting}), and, for the patients with a reduced bolus (Table \ref{tab:pfs_optimisation}), from day 1.

Re-applied to the stable-disease cohort as an internal consistency control, the two exposure-redirecting strategies leave every patient below the RECIST progression threshold under the most adverse admissible reshaping: an optimisation that benefits progressors does not penalise the stable subgroup.

\emph{The findings are qualitative, model-based hypotheses}. The absolute figures rest on operational choices,
\begin{itemize}
 \item the cumulative-exposure proxy for toxicity,
 \item the re-use of parameters fitted under the original pharmacokinetics,
 \item the specific functional forms of the reshaped dosing, and the finite Monte Carlo sampling,
\end{itemize}
 whose particular values are not the point, whereas the direction, ordering, and order of magnitude of the effects are consistent within the modelling framework. A genuine pharmacological toxicity model, resolving drug clearance, peak-concentration effects, and organ-specific thresholds, together with the treatment of the bolus duration as a free parameter beyond the two-day splitting of Strategy~4, are the natural next refinements.

 Further limitations are clearly
 \begin{itemize}
  \item the usage of one calibration protocol only,
  \item the identification of the clinical PFS with the date of assessment,
  \item the fact that the PFS is a composite surrogate endpoint, not always predictive of overall survival,
  \item the lack of separation, in the design, between treatment dose and shape,
  \item and the magnitude of the gain, of the order of 1 week out of the 8-week assessment interval, that might not necessarily be clinically meaningful.
 \end{itemize}

Within these limits, the analysis indicates that optimising the pharmacokinetic parameters of the treatment function under a toxicity constraint, and in particular letting the dosing respond to the patient-specific tumour dynamics, could prolong progression-free survival at approximately preserved cumulative dose. We offer this as qualitative, model-based guidance for the design of metronomic protocols, and as a basis for a more systematic and clinically grounded analysis.

%
% \bibliographystyle{siam}
% \bibliography{bib_ale,bib_metro}

\def\cprime{$'$}

\end{document}